\documentclass[conference]{IEEEtran}
\IEEEoverridecommandlockouts
\usepackage{times}

\usepackage[bookmarks=true]{hyperref}
\usepackage[numbers]{natbib}
\usepackage{multicol}
\usepackage{threeparttable}
\usepackage{tabularx}
\usepackage{amssymb,amsthm}
\newtheorem{assumption}{Assumption}
\newtheorem{definition}{Definition}
\usepackage{amsmath}
\usepackage{float}
\usepackage{acronym}
\usepackage{todonotes}
\usepackage{threeparttable}
\usepackage{color}
\usepackage{mathtools}
\usepackage{booktabs}
\usepackage{multirow}
\usepackage{bm}
\usepackage{soul}
\usepackage{graphicx,epstopdf}
\usepackage{subcaption}
\usepackage{amsthm}
\usepackage{pifont}
\newcommand{\cmark}{\ding{51}}

\usepackage[linesnumbered,boxed,ruled,commentsnumbered]{algorithm2e}

\usepackage{amsmath} 
\usepackage{amssymb} 
\usepackage{algpseudocode} 
\usepackage{algorithmicx} 
\usepackage{graphicx} 
\usepackage{amsfonts} 
\usepackage{caption} 
\usepackage{censor}
\usepackage{titlesec}
\titlespacing*{\subsection}{0pt}{3pt}{2pt}

\newtheorem{proposition}{Proposition}

\title{\LARGE \bf MARVEL: Safe and Resilient Multi-Agent Reinforcement Learning under Actuator-Side Attacks}

\newif\ifanonymous
\anonymousfalse 

\author{
    \ifanonymous
        Author Names Omitted for Anonymous Review
    \else
        Keshawn Smith$^{1}$ \quad
        Mohamadamin Rajabinezhad$^{1}$ \quad
        Shan Zuo$^{1}$%
        \thanks{$^{1}$K.~Smith, M.~Rajabinezhad, and S.~Zuo are with the Department of Electrical and Computer Engineering, University of Connecticut, Storrs, CT 06269, USA.}
    \fi
}

\begin{document}

\maketitle
\thispagestyle{empty}
\pagestyle{empty}

\begin{abstract}

Multi-agent reinforcement learning (MARL) enables cooperative decision-making in connected autonomous vehicles (CAVs), yet ensuring safety under actuator-side corruptions remains challenging. While recent advances in safe reinforcement learning integrate control barrier function (CBF)-based safety filtering and reward shaping to encourage policies to internalize safety constraints, extending this paradigm to address resilience against actuator-side attacks remains largely unexplored. We propose MARVEL, a unified framework for resilience-aware cooperative learning and control that integrates attack-resilient control barrier functions (AR-CBFs) into MARL training. MARVEL combines attack-resilient safety filtering with resilience-aware reward shaping to minimize corrective interventions and preserve future maneuver feasibility, encouraging policies to internalize both safety and resilience objectives. Preliminary CARLA highway experiments using only a nominal CBF-QP at runtime suggest that MARVEL reduces collision rates under attack from 18\% to 4\% and recovery time by 65\% compared with filter-only training, while reducing training-time filter interventions from 28.4\% to 11.3\%. Physical validation on cooperative F1TENTH vehicles is planned.
\end{abstract}

\section{Introduction}
\label{sec:introduction}

MARL enables CAVs to learn cooperative maneuvers through vehicle-to-vehicle (V2V) communication. However, learned policies lack inherent safety guarantees, particularly under actuator-side attacks such as false data injection attacks (FDIAs). CBFs~\cite{ames2019cbf} enforce safety by minimally modifying unsafe commands, while AR-CBFs~\cite{Rajabinezhad2026} accommodate unknown, potentially unbounded FDIAs through adaptive compensation.

Safety filtering restricts unsafe exploration~\cite{cheng2019end,bejarano2025safety}, while barrier-guided reward shaping provides explicit safety feedback~\cite{nilaksh2024barrier}. Their integration can reduce reliance on runtime interventions~\cite{Yang2025}. However, satisfying current attack-compensated constraints does not necessarily preserve subsequent maneuver availability. For instance, maintaining speed under an acceleration attack may be currently admissible but reduce headway and restrict future maneuvers. This challenge is amplified in multi-agent systems, where an attack on one vehicle can restrict the maneuver choices of uncompromised neighbors. Resilient cooperative learning must therefore account for both current constraint satisfaction and the subsequent availability of admissible maneuvers.

We propose MARVEL, a resilience-aware cooperative learning and control framework that integrates adaptive AR-CBF safety filtering with reward shaping. The proposed reward penalizes the selected maneuver's normalized compensated constraint deficit and the fraction of inadmissible maneuvers at the subsequent state. This encourages resilient cooperative decisions while reducing reliance on runtime attack compensation. Our contributions are:
\begin{itemize}
    \item \textbf{Formulation:} We formulate cooperative maneuver learning under actuator-side attacks and introduce the feasible maneuver ratio to quantify maneuver availability under coupled attack-compensated constraints.
    \item \textbf{Methodology:} We develop an AR-CBF-guided learning framework that penalizes current constraint deficits and subsequent maneuver unavailability. We characterize the relationship between constraint deficits and filter intervention and establish sufficient conditions for continuous-time uniform ultimate safety.
    \item \textbf{Evaluation:} We design a simulation-to-hardware evaluation that isolates learned resilience from runtime attack compensation and report preliminary CARLA results.
\end{itemize}
\section{Related Work}
\label{sec:related_work}

\textbf{Safe MARL for CAVs.} Safe MARL methods for connected vehicles pair cooperative policies with CBF safety shields, and robust variants with V2V communication transfer from simulation to hardware on multi-lane highways~\cite{Smith2025}. These methods treat the shield as a fixed component and assume uncompromised actuators. MARVEL trains under actuator attacks and feeds the shield's behavior back into the reward.

\textbf{CBFs in RL training.} Safety filters that project actions onto the safe set during training~\cite{cheng2019end, bejarano2025safety} guarantee safe exploration, but the policy receives no signal about why or how much its action was corrected. Barrier-inspired reward shaping~\cite{nilaksh2024barrier} provides that signal without enforcing safe actions. CBF-RL~\cite{Yang2025} combines the two, rewarding the size of the current correction under a nominal CBF. MARVEL differs in two respects: it measures the correction against an attack-compensated constraint, and it adds a term that preserves future feasible maneuvers.

\textbf{Attack-resilient safety.} Input-to-state safe CBFs keep an enlarged safe set invariant under bounded disturbances~\cite{kolathaya2018issf}, while attack-aware CBF methods rely on estimators, redundancy, or known failure patterns~\cite{usevitch2022adversarial,zhang2025faults}. AR-CBFs~\cite{Rajabinezhad2026} require none of these: an adaptive term compensates for unknown, unbounded control-input attacks and guarantees uniform ultimate safety. Like other safety filters, however, they correct only the current command. MARVEL uses the AR-CBF during training so that the policy learns to avoid states where compensation leaves few safe maneuvers.
\begin{figure*}[!t]
    \centering
    \includegraphics[width=1.0\linewidth]{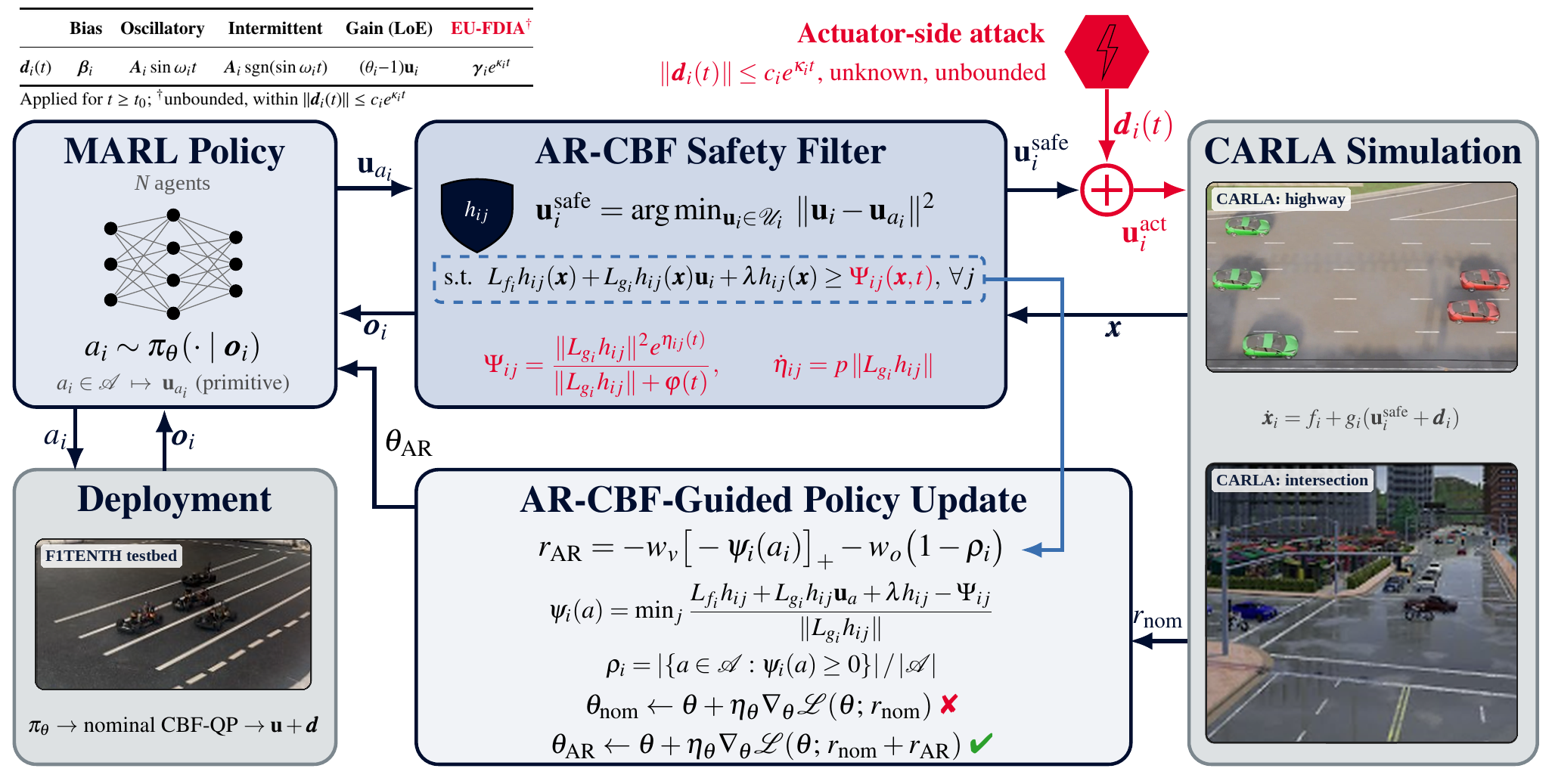}
    \vspace{-6pt}
    \caption{\textbf{MARVEL architecture.} Each agent's MARL policy picks a discrete maneuver from local observations and V2V messages. In training, the AR-CBF filter~\eqref{eq:arcbf_qp} minimally corrects the chosen primitive before it is executed under an actuator-side attack $\bm d_i(t)$, and the reward~\eqref{eq:ar_reward} penalizes that correction and any loss of safe maneuvers at the next state. At deployment, the policy runs with a nominal CBF-QP}
    \label{fig:MARVEL_RSS}
    \vspace{-0.5cm}
\end{figure*}

\section{Problem Formulation}
\label{sec:problem_formulation}

We consider $N$ CAVs that coordinate through V2V communication while an adversary corrupts their control inputs, and define the threat model, safety and maneuver feasibility, and the resulting cooperative decision problem.

\subsection{Multi-Agent System and Threat Model}
\label{sec:threat_model}

Let the CAVs be indexed by $\mathcal{V}=\{1,\ldots,N\}$. An adversary injects a control-input FDIA $\boldsymbol{d}_i(t)\in\mathbb{R}^m$ into the controller-to-actuator channel of each attacked vehicle ($\boldsymbol{d}_i\equiv\boldsymbol{0}$ otherwise), so that the actuator receives $\boldsymbol{u}_i^{\mathrm{act}}=\boldsymbol{u}_i+\boldsymbol{d}_i(t)$ and
\begin{equation}
    \dot{\boldsymbol{x}}_i = f_i(\boldsymbol{x}_i) + g_i(\boldsymbol{x}_i)\big(\boldsymbol{u}_i + \boldsymbol{d}_i(t)\big),
    \label{eq:vehicle_dynamics}
\end{equation}
where $\boldsymbol{x}_i\in\mathbb{R}^{n}$ is the vehicle state, $\boldsymbol{u}_i\in\mathcal{U}_i\subseteq\mathbb{R}^{m}$ is the commanded input, and $f_i$, $g_i$ are locally Lipschitz.



\begin{assumption}[Actuator-side attack]
\label{assump:fdia}
The actuator-side attack $\boldsymbol{d}_i(t)$ grows at most
exponentially (EU-FDIA), satisfying $\|\boldsymbol{d}_i(t)\|
\leq c_i e^{\kappa_i t}$, $\forall t\geq 0$,
where $c_i>0$ and $\kappa_i\geq 0$ are unknown magnitude
and growth-rate constants, respectively.
\end{assumption}

Assumption~\ref{assump:fdia} admits bounded, polynomially or exponentially growing, and discontinuous attacks with no known bound on their magnitude. Observations, V2V messages, and the vehicle dynamics are uncompromised. The policies act at decision steps $k$ with interval $\Delta t$. At step $k$, agent $i$ receives a local observation $o_{i,k}$ containing ego-state measurements, environmental information, and the states of its V2V neighbors $\mathcal{N}_i$.

\subsection{Safety and Maneuver Feasibility}
\label{sec:safety_objectives}

Let $\boldsymbol{x}$ denote the joint state. Each safety-critical interaction $(i,j)\in\mathcal{E}_s$, vehicle--vehicle or vehicle--obstacle, is encoded by a continuously differentiable $h_{ij}$ with relative degree one with respect to $\boldsymbol{u}_i$, i.e., $L_{g_i}h_{ij}(\boldsymbol{x})\neq 0$, defining
\begin{equation}
    \mathcal{C}_{ij} = \left\{\boldsymbol{x} : h_{ij}(\boldsymbol{x}) \geq 0\right\},
    \qquad
    \mathcal{C} = \bigcap_{(i,j)\in\mathcal{E}_s}\mathcal{C}_{ij}.
    \label{eq:safe_set}
\end{equation}
Because forward invariance of $\mathcal{C}$ cannot be guaranteed under unbounded attacks, we adopt the following notion of safety.

\begin{definition}[Uniform Ultimate Safety~\cite{Rajabinezhad2026}]
\label{def:uus}
The set $\mathcal{C}$ is uniformly ultimately safe (UUS) if, for every compact set of initial conditions $\mathcal{X}_0\subset\mathcal{C}$, there exist finite constants $\varepsilon\geq 0$ and $T\geq 0$ such that every closed-loop trajectory satisfies $h_{ij}(\boldsymbol{x}(t))\geq-\varepsilon$ for $t\in[t_0,t_0+T)$ and $h_{ij}(\boldsymbol{x}(t))\geq 0$ for all $t\geq t_0+T$ and all $(i,j)\in\mathcal{E}_s$.
\end{definition}

Trajectories may thus leave $\mathcal{C}$ by at most $\varepsilon$ but must return within $T$ and remain there.

At each step $k$, agent $i$ selects a discrete maneuver $a_{i,k}\in\mathcal{A}_i$ from six available actions ($|\mathcal{A}_i|=6$): lane keeping, left lane change, right lane change, acceleration, deceleration, and emergency stop. Each maneuver corresponds to a control primitive $\boldsymbol{u}_a\in\mathcal{U}_i$ from a finite library. We define the feasible maneuver set and its corresponding ratio as
\begin{equation}
    \begin{aligned}
        \mathcal{A}_i^{\mathrm{safe}}(\boldsymbol{x},t)
        &= \left\{a\in\mathcal{A}_i :
        \psi_i(\boldsymbol{x},t,a)\geq 0\right\},\\
        \rho_i(\boldsymbol{x},t)
        &= \frac{|\mathcal{A}_i^{\mathrm{safe}}(\boldsymbol{x},t)|}
        {|\mathcal{A}_i|}.
    \end{aligned}
    \label{eq:safe_action_set}
\end{equation}
where $\Psi_i$ (Sec.~\ref{sec:methodology}) denotes the minimum margin across all attack-compensated AR-CBF constraints for primitive $\boldsymbol{u}_a$. Attack compensation can tighten these constraints, reducing the set of feasible maneuvers and limiting subsequent decision-making flexibility. Since each vehicle's maneuver influences its neighbors' safety constraints, preserving maneuver feasibility is a cooperative objective.

\subsection{Resilient Cooperative Decision-Making}
\label{sec:cooperative_decision}

We model cooperative maneuver selection as a partially observable Markov game
\begin{equation}
    \mathcal{G} = \left(\mathcal{V},\mathcal{S},\{\mathcal{A}_i\},\{\mathcal{O}_i\},P,R^{\mathrm{nom}},\gamma\right),
    \label{eq:markov_game}
\end{equation}
with joint state space $\mathcal{S}$, action and observation spaces $\mathcal{A}_i$ and $\mathcal{O}_i$, transition model $P$ induced by~\eqref{eq:vehicle_dynamics}, cooperative driving reward $R^{\mathrm{nom}}$, and discount factor $\gamma\in[0,1)$. Each agent acts through a decentralized policy $a_{i,k}\sim\pi_{\theta_i}(\cdot\mid o_{i,k})$. 

Let $P_{\mathcal D}$ denote the distribution of actuator-side attack scenarios used during training. We seek decentralized policies that maximize the expected discounted team return
\begin{equation}
\label{eq:robust_objective}
    \max_{\theta}\;
    \mathbb{E}_{\theta,P_{\mathcal D}}\!
    \left[
        \sum_{k=0}^{K-1}\gamma^k
        \frac{1}{N}\sum_{i\in\mathcal V} r_{i,k}
    \right],
\end{equation}
where $K$ is the number of decision steps in the episode and $r_{i,k}$ is the per-agent reward defined in Sec.~\ref{sec:arcbf_reward}. The expectation is over initial conditions, attack scenarios, and rollouts of the policies with the training-time AR-CBF filter. Proposition~\ref{prop:arcbf_uus} gives sufficient conditions for uniform ultimate safety of the continuous-time filtered system. Our central hypothesis is that learning from attack-resilient safety margins and future maneuver feasibility yields resilience to actuator-side attack beyond what a runtime safety filter alone provides.

\section{Methodology}
\label{sec:methodology}
We propose MARVEL, a unified framework for resilience-aware cooperative learning and control under actuator-side attacks. As illustrated in Fig.~\ref{fig:MARVEL_RSS}, MARVEL adopts the cooperative MARL methodology of~\cite{Smith2025} and integrates AR-CBF safety filtering with resilience-aware reward shaping. A maneuver satisfying the current attack-compensated constraints may lead to a state with fewer feasible maneuvers. To address this, we construct policy feedback from the selected maneuver's normalized constraint deficit and the feasible maneuver ratio at the subsequent state. This encourages constraint-compatible decisions while preserving future maneuver availability under evolving attack compensation.

\subsection{AR-CBF Safety Filter}
\label{sec:arcbf_filter}

Following~\cite{Rajabinezhad2026}, we augment each relative-degree-one barrier condition with an adaptive compensation term. Using the relative interaction dynamics, we define the compensated constraint residual as
\begin{equation}
    \begin{aligned}
        c_{ij}(\boldsymbol{x},t,\boldsymbol{u}_i)
        := {}&
        L_{f_i}h_{ij}(\boldsymbol{x})
        +L_{g_i}h_{ij}(\boldsymbol{x})\boldsymbol{u}_i\\
        &+\lambda h_{ij}(\boldsymbol{x})
        -\Psi_{ij}(\boldsymbol{x},t),
    \end{aligned}
    \label{eq:arcbf_residual}
\end{equation}
where the adaptive compensation term is given by
\begin{equation}
    \Psi_{ij}
    =
    \frac{\|L_{g_i}h_{ij}\|^2e^{\eta_{ij}(t)}}
         {\|L_{g_i}h_{ij}\|+\varphi(t)},
    \qquad
    \dot{\eta}_{ij}=p\|L_{g_i}h_{ij}\|.
    \label{eq:compensation}
\end{equation}
Here, $\lambda,p>0$, $\varphi(t)>0$ satisfies the regularization conditions in~\cite{Rajabinezhad2026}, and $\eta_{ij}(0)=\eta_0\geq0$ is reset at each episode.

Given the nominal control primitive $\boldsymbol{u}_{a_{i,k}}$ associated with maneuver $a_{i,k}$, the AR-CBF filter computes the minimally modified command by solving
\begin{equation}
    \begin{aligned}
        \boldsymbol{u}_i^{\mathrm{safe}}
        ={}&
        \arg\min_{\boldsymbol{u}_i\in\mathcal{U}_i}
        \frac12
        \|\boldsymbol{u}_i-\boldsymbol{u}_{a_{i,k}}\|^2\\
        \text{s.t.}\quad&
        c_{ij}(\boldsymbol{x},t,\boldsymbol{u}_i)\geq0,
        \quad \forall j:(i,j)\in\mathcal{E}_s,
    \end{aligned}
    \label{eq:arcbf_qp}
\end{equation}
where $\mathcal{U}_i$ denotes the admissible control-input set. Actuator-side attacks are injected downstream of the safety filter, yielding $\boldsymbol{u}_i^{\mathrm{act}}=\boldsymbol{u}_i^{\mathrm{safe}}+\boldsymbol{d}_i(t)$.


\textbf{Continuous-time safety.}
Following the compensated-barrier argument
of~\cite{Rajabinezhad2026}, we state explicitly the
conditions needed for finite-time recovery.

\begin{proposition}
\label{prop:arcbf_uus}
Let $\mathcal E_s$ be fixed and finite, and fix the
initial adaptive gains. Suppose the attacked closed
loop admits complete, absolutely continuous trajectories,
the QP~\eqref{eq:arcbf_qp} is feasible and its constraints
are enforced almost everywhere, and the complete
interaction dynamics satisfy
\[
\dot h_{ij}
=
L_{f_i}h_{ij}
+
L_{g_i}h_{ij}
\bigl(\boldsymbol u_i^{\mathrm{safe}}
      +\boldsymbol d_i\bigr).
\]
For every compact $\mathcal X_0\subset\mathcal C$,
suppose there exist finite constants
$M\ge0$, $\sigma>0$, and $T_d\ge0$, uniform over
the initial states, initial times, and trajectories
under consideration, such that, for every
$(i,j)\in\mathcal E_s$,
\begin{equation}
\Psi_{ij}
-\|L_{g_i}h_{ij}\|\,\|\boldsymbol d_i\|
\ge
\begin{cases}
-M, & t_0\le t<t_d,\\
\sigma, & t\ge t_d,
\end{cases}
\label{eq:compensation_margin}
\end{equation}
almost everywhere, where $t_d=t_0+T_d$.
Then $\mathcal C$ is UUS, with excursion bound
$\varepsilon=M/\lambda$ 


\end{proposition}

\begin {proof}
The enforced constraint and Cauchy--Schwarz inequality
give, almost everywhere, $\dot h_{ij}+\lambda h_{ij}
=
c_{ij}+\Psi_{ij}
+L_{g_i}h_{ij}\boldsymbol d_i
\ge
\Psi_{ij}
-\|L_{g_i}h_{ij}\|\,\|\boldsymbol d_i\|$. Since $h_{ij}(\boldsymbol x(t_0))\ge0$, comparison on
$[t_0,t_d]$ yields $h_{ij}\ge-M/\lambda$.
For $s=t-t_d\ge0$, a second comparison gives $h_{ij}(\boldsymbol x(t))
\ge
\frac{\sigma}{\lambda}
-\frac{M+\sigma}{\lambda}e^{-\lambda s}$.
This lower bound remains above $-M/\lambda$ and is
nonnegative whenever
$s\ge\lambda^{-1}\log(1+M/\sigma)$.
The common bounds apply to every interaction,
establishing the claim.
\end{proof}

\textbf{Closed-form evaluation.}
At each filter evaluation, $\boldsymbol{x}$, $t$, and $\eta_{ij}(t)$ are fixed, so $\Psi_{ij}$ does not depend on $\boldsymbol{u}_i$ and online adaptation preserves the affine constraint structure of~\eqref{eq:arcbf_qp}.
For a single constraint with $\mathcal{U}_i=\mathbb{R}^m$,
the Euclidean projection, following~\cite{Yang2025}, yields
\begin{equation}
\boldsymbol{u}_i^{\mathrm{safe}}
=
\boldsymbol{u}_{a_{i,k}}
+
\frac{[-c_{ij}(\boldsymbol{x},t,\boldsymbol{u}_{a_{i,k}})]_+}
{\|L_{g_i}h_{ij}(\boldsymbol{x})\|^2}
(L_{g_i}h_{ij}(\boldsymbol{x}))^\top,
\end{equation}
where $[z]_+:=\max\{z,0\}$. The magnitude of this
correction motivates the normalized constraint deficit
in Section~\ref{sec:arcbf_reward}.
With input bounds or multiple constraints, we solve
the full QP.



\textbf{Safety scope and sampling.} Proposition~\ref{prop:arcbf_uus} establishes continuous-time UUS under the stated assumptions. Motivated by the continuous-to-discrete analysis in~\cite[Theorem~1]{Yang2025}, we enforce the AR-CBF constraints at discrete control updates. Extending this guarantee to sampled-data nonlinear multi-agent systems under actuator-side attacks and adaptive compensation requires further analysis.



\subsection{AR-CBF-Guided Reward}
\label{sec:arcbf_reward}

Filtering changes the executed commands and the resulting
training trajectories. We additionally provide explicit
feedback on the proposed maneuver's compatibility with
the compensated constraints and on maneuver availability
at the next state.

\textbf{Normalized AR-CBF margin.}
Using the nonzero control-effectiveness rows assumed above,
define
\begin{equation}
\psi_i(\boldsymbol{x},t,a)
=
\min_{j:(i,j)\in\mathcal{E}_s}
\frac{
c_{ij}(\boldsymbol{x},t,\boldsymbol{u}_a)
}{
\|L_{g_i}h_{ij}(\boldsymbol{x})\|
}.
\label{eq:margin}
\end{equation}
Thus, $\psi_i\geq0$ if and only if the primitive
$\boldsymbol{u}_a$ satisfies every compensated barrier
inequality. When $\psi_i<0$, $-\psi_i$ is the largest
Euclidean distance from $\boldsymbol{u}_a$ to an individual
admissible half-space. Dependence on the current adaptive
states is implicit. If no barrier rows are present, we
set $\psi_i=+\infty$, giving zero violation penalty.

The normalized deficit provides an intervention proxy.
Whenever \eqref{eq:arcbf_qp} is feasible,
\begin{equation}
[-\psi_i(\boldsymbol{x},t,a)]_+
\leq
\|\boldsymbol{u}_i^\star(a)-\boldsymbol{u}_a\|,
\label{eq:intervention_bound}
\end{equation}
where $\boldsymbol{u}_i^\star(a)$ is the optimizer of
\eqref{eq:arcbf_qp} with reference $\boldsymbol{u}_a$.
Indeed, every feasible command belongs to each admissible
half-space, so its correction bounds the distance to
each half-space and hence their maximum.
Equality holds when a single-half-space Euclidean
projection is feasible for the full QP, including
the input limits.

\textbf{Reward.} Each agent receives $r_{i,k}=R^{\mathrm{nom}}_{i,k}+r^{\mathrm{AR}}_{i,k}$. Letting $\rho_{i,k+1}:=\rho_i(\boldsymbol{x}_{k+1},t_{k+1})$ from~\eqref{eq:safe_action_set}, evaluated with the updated adaptive gains, we define
\begin{equation}
    r^{\mathrm{AR}}_{i,k}
    = -w_v\underbrace{\big[-\psi_i(\boldsymbol{x}_k,t_k,a_{i,k})\big]_+}_{\text{correction}}
      -w_o\underbrace{\big(1-\rho_{i,k+1}\big)}_{\text{feasibility}},
    \label{eq:ar_reward}
\end{equation}
where $w_v,w_o>0$. The correction term vanishes when the selected primitive satisfies all compensated constraints and otherwise lower-bounds the required correction by~\eqref{eq:intervention_bound}. The feasibility term penalizes the fraction of inadmissible primitives at the next state. Since all candidate maneuvers are evaluated at the same $t_{k+1}$, the growth of $\Psi_{ij}$ largely affects them alike, so this term differentiates maneuvers rather than elapsed time. Maneuver availability is defined over the finite primitive library and does not guarantee recursive feasibility of the continuous-control QP.

\subsection{Training and Deployment}
\label{sec:training_deployment}

During training, each agent samples $a_{i,k}\sim\pi_{\theta_i}(\cdot\mid o_{i,k})$, the filter~\eqref{eq:arcbf_qp} computes $\boldsymbol{u}_i^{\mathrm{safe}}$, and CARLA executes $\boldsymbol{u}_i^{\mathrm{safe}}+\boldsymbol{d}_i(t)$ with $\boldsymbol{d}\sim P_{\mathfrak{D}}$. The policies are updated with $r_{i,k}$ using the cooperative MARL algorithm of~\cite{Smith2025}. Under the conditions of Proposition~\ref{prop:arcbf_uus}, the continuous-time training filter keeps $\mathcal{C}$ uniformly ultimately safe, and the reward~\eqref{eq:ar_reward} exposes the policy to the constraint tightening that attack compensation induces.

Because $\eta_{ij}$ grows whether or not an attack is present, the AR-CBF becomes increasingly conservative over long horizons. Resetting $\eta_{ij}$ at each episode bounds this conservatism during training, but no such reset is available at deployment. The policy is therefore deployed with a nominal CBF-QP ($\Psi_{ij}\equiv 0$), which is designed for the attack-free system and provides no guarantee under $\boldsymbol{d}_i$. Any resilience to actuator-side attacks at deployment must therefore come from the learned policy. Sec.~\ref{sec:experiments} evaluates each policy with the nominal CBF-QP and evaluates MARVEL without a runtime filter to isolate this learned resilience.

\section{Experimental Design and Preliminary Results}
\label{sec:experiments}

Our evaluation investigates whether resilience-aware learning reduces safety filter reliance, improves resilience under actuator-side attacks, and transfers to physical systems without explicit runtime attack compensation. We test three hypotheses:
\begin{itemize}
    \item[\textbf{H1}] The correction term reduces the frequency and magnitude of training-time safety interventions relative to filtering alone.
    \item[\textbf{H2}] The feasibility term reduces safety excursions and recovery time under actuator-side attacks without explicit runtime attack compensation.
    \item[\textbf{H3}] Under attack, MARVEL with a nominal CBF-QP approaches the safety performance of its AR-CBF counterpart with fewer interventions, and these benefits transfer to hardware.
\end{itemize}

\subsection{Experimental Setup}
\label{sec:setup}

\textbf{Simulation.} We train in CARLA~\cite{Dosovitskiy2017} (v0.9.14, synchronous mode, $\delta t=0.05$\,s) on a multi-lane highway with three CAVs and three hazardous vehicles exhibiting abrupt braking, speed variations, and lane changes. Initial conditions and hazard placement are randomized across episodes. Policies operate at 10\,Hz with V2V communication at 5\,Hz. Vehicle--vehicle safety is characterized by the time-headway barrier $h_{ij}=\Delta p_{ij}-\tau v_i-d_{\min}$~\cite{Ames2014}, with additional constraints for lane and road boundaries. Because hazardous vehicles are not governed by these constraints, their abrupt braking and lane changes can drive a CAV into states where the safety-filter QP is infeasible under input bounds, so collisions and barrier excursions can occur even without actuator-side attacks.

\textbf{Attacks.} Following~\cite{Rajabinezhad2026}, actuator-side attacks $\boldsymbol{d}_i(t)$ are injected into the acceleration channel of randomly selected agents at random onset times. We consider bias, oscillatory, intermittent, gain-based loss-of-effectiveness (LoE), and exponentially unbounded FDIA (EU-FDIA) attacks, with unseen attack parameters and onset times reserved for evaluation.

\textbf{Training and variants.} All variants (Table~\ref{tab:variants}) adopt the MARL architecture and learning hyperparameters of~\cite{Smith2025} and are trained from the same random initialization with a single seed for 100 episodes of up to 400 decision steps. We set $\lambda=1.0$, $p=0.1$, $w_v=0.5$, and $w_o=1.0$ where applicable. CBF-RL~\cite{Yang2025} is adapted to the cooperative setting. MARVEL w/o rt.\ filter uses the trained MARVEL policy without a runtime safety filter. All other policies are evaluated using the nominal CBF-QP over 50 episodes per condition, with and without actuator-side attacks, under matched initial conditions and attack realizations. 

\begin{table}[t]
    \centering
    \caption{Training configurations. Corr. and Feas. denote the correction and feasibility reward components, respectively.}
    \label{tab:variants}
    \setlength{\tabcolsep}{3pt}
    \footnotesize
    \begin{tabular}{lccc}
        \hline
        Method & Filter & Corr. & Feas. \\
        \hline
        Nominal~\cite{Smith2025} & -- & -- & -- \\
        CBF-RL~\cite{Yang2025} & CBF & \cmark & -- \\
        Filter only & AR-CBF & -- & -- \\
        MARVEL w/o feas. & AR-CBF & \cmark & -- \\
        \textbf{MARVEL} & AR-CBF & \cmark & \cmark \\
        \hline
    \end{tabular}
\end{table}

\textbf{Hardware.} Policies will be deployed without fine-tuning on 1/10-scale F1TENTH vehicles equipped with Jetson Orin Nano computers and wireless V2V communication. Actuator-side attacks will be emulated downstream of the safety filter.

\textbf{Metrics.} We assess safety through collision rate, maximum barrier excursion $\varepsilon=\max_t[-\min_{ij}h_{ij}]_+$, and recovery time $T$ (Definition~\ref{def:uus}). Filter reliance is measured by intervention frequency and correction magnitude $\|\boldsymbol{u}_i^{\mathrm{safe}}-\boldsymbol{u}_{a_{i,k}}\|$. We also report mean and minimum feasible maneuver ratios, task success, nominal return, and average speed.

\subsection{Preliminary Results}
\label{sec:prelim}

The initial evaluation focuses on H1 and H2 using single-seed training and FDIA during evaluation. All policies except MARVEL w/o rt.\ filter use the same nominal CBF-QP at runtime.

\begin{figure}[t]
    \centering
    \includegraphics[width=\columnwidth]{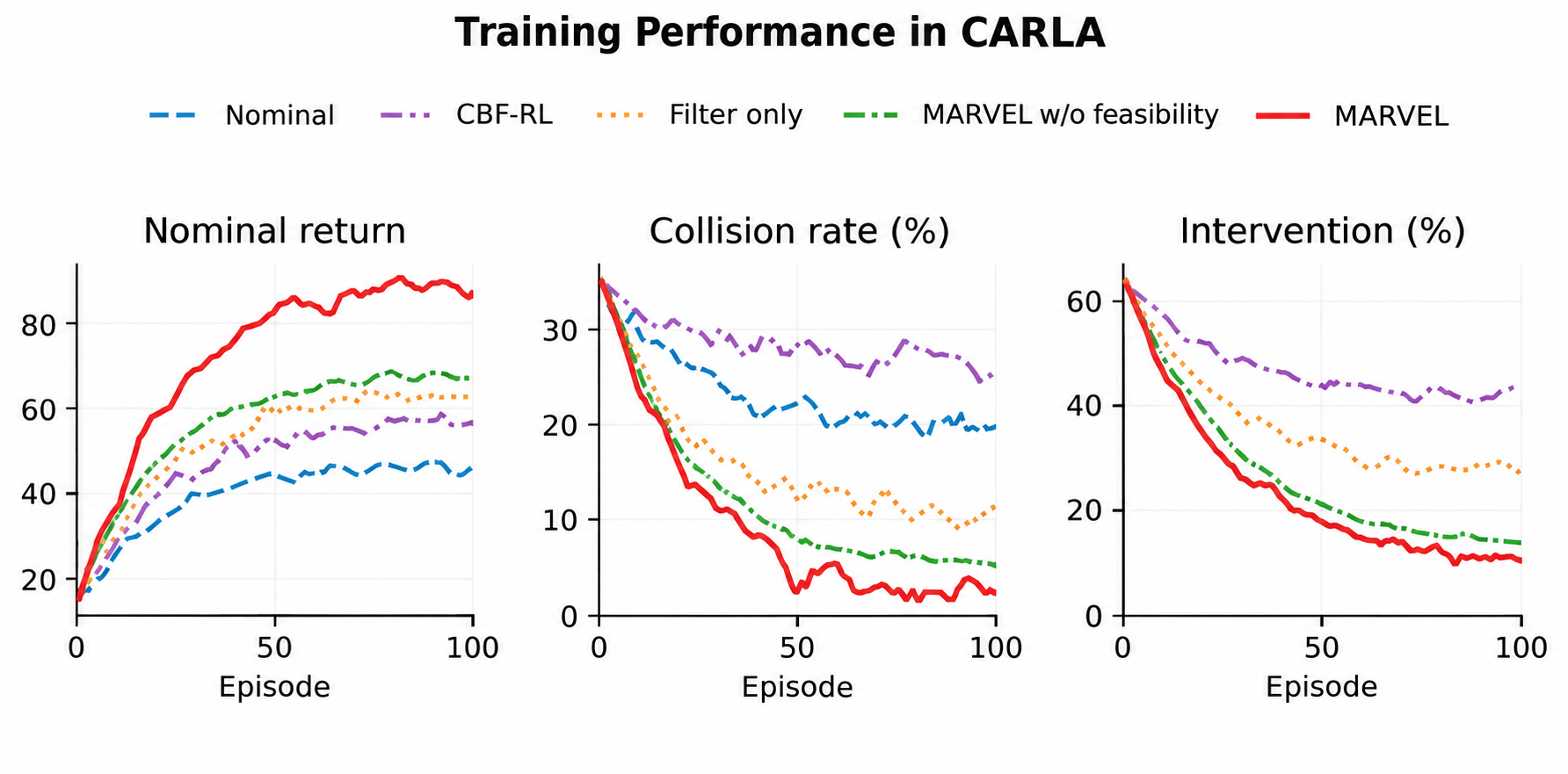}
    \caption{Training performance in CARLA across MARVEL and baseline configurations, measured by nominal return, collision rate, and safety filter intervention frequency.}
    \label{fig:training}
\end{figure}

\textbf{H1: Safety filter reliance.} Figure~\ref{fig:training} shows that the correction term reduces training-time intervention frequency from 28.4\% (filter only) to 16.2\% (MARVEL w/o feasibility), with the feasibility term further reducing it to 11.3\%. These results suggest that resilience-aware reward shaping encourages constraint-compatible decisions while reducing reliance on safety filter interventions.

\textbf{H2: Resilience under attack.} Nonzero attack-free collision rates in Table~\ref{tab:prelim} reflect hazardous-vehicle interactions rather than filter failure. Under FDIA, MARVEL achieves a 4\% collision rate and 94\% task success without explicit runtime attack compensation, compared with 30\% and 56\% for CBF-RL. Relative to MARVEL w/o feas., incorporating the feasibility term reduces safety excursions from 1.12 to 0.48\,m and recovery time from 2.48 to 1.26\,s, while increasing the mean feasible maneuver ratio from 0.66 to 0.82. Removing the runtime CBF-QP raises the collision rate to 20\%, indicating that the learned policy and the nominal runtime filter play complementary roles. These preliminary findings suggest that preserving future maneuver availability improves resilience to actuator-side attacks.

\begin{table}[t]
    \centering
    \caption{Performance under nominal and FDIA conditions (50 episodes per condition). All policies use a nominal CBF-QP at runtime except MARVEL w/o rt.\ filter, which runs the MARVEL policy without a runtime filter. Coll.: collision rate (\%), $\varepsilon$: mean maximum safety excursion (m), $T$: recovery time (s), Int.: intervention frequency (\%), $\bar{\rho}$: mean feasible maneuver ratio, Succ.: success rate (\%).}
    \label{tab:prelim}
    \setlength{\tabcolsep}{3pt}
    \footnotesize
    \begin{tabular}{llcccccc}
        \hline
        Method & Attack & Coll.$\downarrow$ & $\varepsilon\downarrow$ & $T\downarrow$ & Int.$\downarrow$ & $\bar{\rho}\uparrow$ & Succ.$\uparrow$ \\
        \hline
        Nominal & -- & 8 & 0.42 & 1.35 & 24.6 & 0.72 & 90 \\
                & \cmark & 28 & 2.31 & 4.82 & 41.8 & 0.43 & 68 \\
        \hline
        CBF-RL & -- & 2 & 0.13 & 0.58 & 15.6 & 0.83 & 96 \\
               & \cmark & 30 & 2.46 & 5.14 & 43.2 & 0.41 & 56 \\
        \hline
        Filter only & -- & 2 & 0.18 & 0.74 & 22.3 & 0.78 & 96 \\
                    & \cmark & 18 & 1.64 & 3.61 & 36.5 & 0.54 & 78 \\
        \hline
        MARVEL w/o rt. filter & -- & 4 & 0.24 & 0.91 & 19.4 & 0.81 & 94 \\
                          & \cmark & 20 & 1.78 & 3.84 & 32.6 & 0.58 & 76 \\
        \hline
        MARVEL w/o feas. & -- & 0 & 0.09 & 0.42 & 11.8 & 0.85 & 98 \\
                         & \cmark & 12 & 1.12 & 2.48 & 23.7 & 0.66 & 86 \\
        \hline
        \textbf{MARVEL} & -- & 0 & 0.06 & 0.31 & 8.4 & 0.91 & 98 \\
                        & \cmark & 4 & 0.48 & 1.26 & 14.2 & 0.82 & 94 \\
        \hline
    \end{tabular}
\end{table}

\textbf{Planned extensions.} By Stage~2, we will train all variants to convergence across multiple seeds, report confidence intervals, compare runtime filter configurations, and assess parameter sensitivity. We will extend evaluation to a real two-lane highway with static and dynamic obstacles, consider a broader range of actuator-side attacks, and deploy MARVEL on F1TENTH vehicles to validate H3.
\section{Conclusion}
\label{sec:conclusion}

We introduced MARVEL, which trains cooperative MARL policies under actuator-side attacks by pairing an AR-CBF safety filter with a reward that penalizes both the filter's correction and the loss of feasible future maneuvers. The correction term lower-bounds the filter's intervention, and under the stated conditions, the continuous-time training filter is uniformly ultimately safe. Preliminary CARLA results suggest that this reward reduces reliance on the filter and improves resilience when the policy runs with only a nominal CBF-QP. Future work will complete the multi-seed evaluation, validate sim-to-real transfer on F1TENTH vehicles, and study how the feasibility term scales with the number of agents and attack severity.









\newpage
\bibliographystyle{plainnat}
\bibliography{references}

\end{document}